\documentclass[9pt]{ieeeconf}

\usepackage{bm} 
\usepackage{siunitx}
\robustify\bfseries
\usepackage{booktabs}
\usepackage{graphicx}
\usepackage{subcaption}
\usepackage[capitalize,nameinlink]{cleveref}
\usepackage{cite} 
\usepackage{tikz}
\crefname{equation}{}{}
\Crefname{equation}{Equation}{Equations}

\title{Differentiating a Biophysically Plausible Model of the Auditory System}

\addauthor{Malcolm Slaney}{1,2}
\addauthor{Matthew B. Fitzgerald}{3}

\addaffiliation{1}{CCRMA, Stanford University, Stanford CA 94305}
\addaffiliation{2}{International Computer Science Institute, Berkeley, CA 94704}
\affiliationbreak
\addaffiliation{3}{Department of Otolaryngology – Head \& Neck Surgery (OHNS), Stanford University, Stanford, CA 94305}

\begin{document}

\maketitle
\begin{tikzpicture}[remember picture, overlay]
  \node[
    anchor=north,
    yshift=-0.35cm,          
    draw=black,              
    line width=0.5pt,
    inner sep=4pt,
    text width=\textwidth,
    align=center
  ] at (current page.north) {
    \footnotesize
    Published in the \textit{Proceedings of the 2026 Asilomar Conference on Signals, Systems, and Computers (Oct. 25th - Oct. 28th, 2026)}. \\
  };
\end{tikzpicture}

\begin{abstract}
The human auditory system effortlessly processes signals across nearly 100 dB of dynamic range, utilizing mechanical and electrical mechanisms that adapt wide-range audio into low-dynamic-range neural spike trains. Conventional neural networks struggle to capture this adaptability, often relying on distillation processes that inherently reduce parameter precision and dynamic range. To address this gap and enable the development of hyper-personalized auditory models, we describe fully differentiable, biophysically inspired models that integrate cochlear filtering with an adaptive feedback loop. Because tailored hearing solutions require fitting models to individual data, we show that our architecture seamlessly integrates into standard machine learning training loops. In this work, we detail the model's architecture, demonstrate that this non-matrix-oriented network can be successfully optimized to fit a specific subject's unique auditory capabilities, and outline its future integration into a complete, hyper-personalized hearing enhancer.
\end{abstract}

\section{Introduction}
\label{sec:intro}

We are interested in building differentiable, hyper-personalized models of a subject’s auditory system, freezing this model, and then using machine-learning techniques to design a personalized audio enhancer. Others are approaching this problem from their own angles \cite{rosen_differentiable_2026, drakopoulos_dnn-based_2023, gonzalez_controllable_2025, marttila_differentiable_2026, souchaud_white-box_2025, tu_data-driven_2023}, and here we describe solutions for some of the fundamental issues with these models.

Current hearing aid technologies are based almost entirely on measurements of a subject's pure tone thresholds. These thresholds are the lowest sound level (in dB) at which the subject can hear the tone. The tones are often measured at the following frequencies: 250, 500, 1000, 2000, 3000, 4000, 6000, and 8000 Hz. This audiogram is then used to derive a prescription, for example, via NAL-NL2 \cite{keidser_nal-nl2_2011}, that prescribes the compression–gain curve that converts incoming sound into a sound range that is both audible and not painful. 

\begin{figure}[!bp]
  \centering
  \centerline{\includegraphics[width=.9\columnwidth]{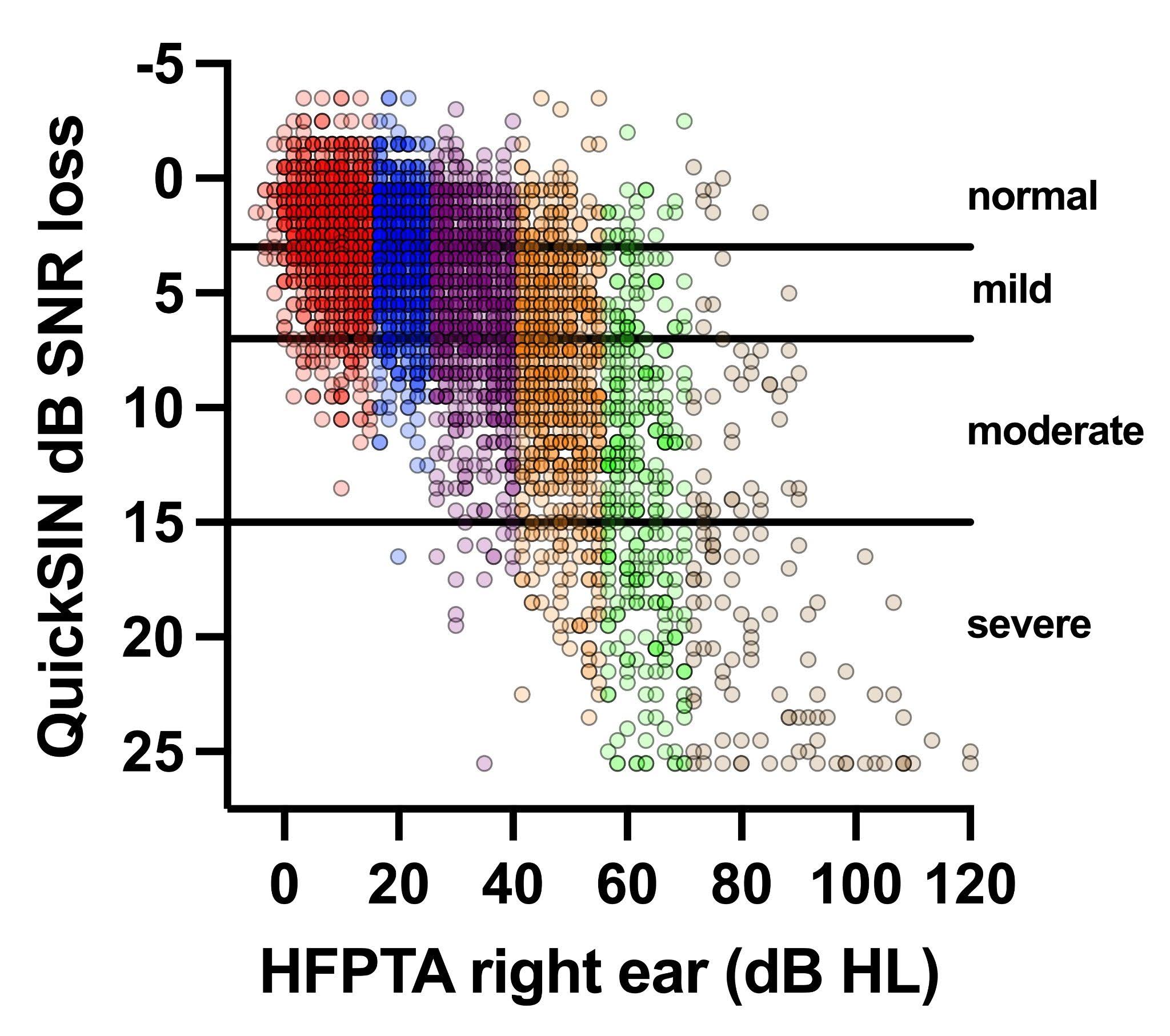}}
  \caption{QuickSIN speech reception threshold (SRT) vs. high-frequency pure tone average for 5808 patients from the Stanford Ear Clinic, showing a wide range of speech in noise (SPiN) performance for the same HFPTA.}
  \label{fig:QuickSINvsHFPTA}
\end{figure}

Unfortunately, as described by Fitzgerald \cite{fitzgerald_preliminary_2023, fitzgerald_speech--noise_2024} and others, the pure tone thresholds do not predict the entire range of hearing problems. Figure \ref{fig:QuickSINvsHFPTA} reproduces a result from our clinic, comparing the high-frequency pure-tone average (HFPTA) versus performance on a speech perception in noise (SPiN) task.  The HFPTA includes just the threshold frequencies greater than or equal to 1000 Hz and is used because it better predicts speech abilities \cite{wilson_clinical_2011, smoorenburg_speech_1992}.

SPiN is a critical problem for many patients and the QuickSIN test \cite{killion_development_2004} quantifies performance in terms of the speech reception threshold (SRT). The SRT gives the signal to noise ratio (SNR) in dB, for which the subject achieves 50\% correct on the SPiN test.

Normal listeners can correctly identify the majority of the words down as low as 0 dB SNR. At the other end of the scale, at high SNRs ($>12$ dB), patients may be able to hear the words but have severe difficulty understanding them in the presence of noise. Figure \ref{fig:QuickSINvsHFPTA} is interesting because for any one HFPTA, a column in the plot, the QuickSIN score for any individual patient can vary by as much as 15 dB.

This range indicates that there is a large variation in a patient's abilities that is not captured by the HFPTA, and thus not treatable with a conventional hearing aid. Thus, we are interested in applying modern machine learning (ML) ideas to create personalized models of a subject's auditory system, from cochlea to cortex. Then using this model as a neural proxy \cite{ben_hayes_introduction_nodate} allows us to design an enhancer that modifies the incoming audio to maximize performance on any desired perceptual task, including SPiN.

\begin{figure}[!tbp]
  \centering
  \centerline{\includegraphics[width=\columnwidth]{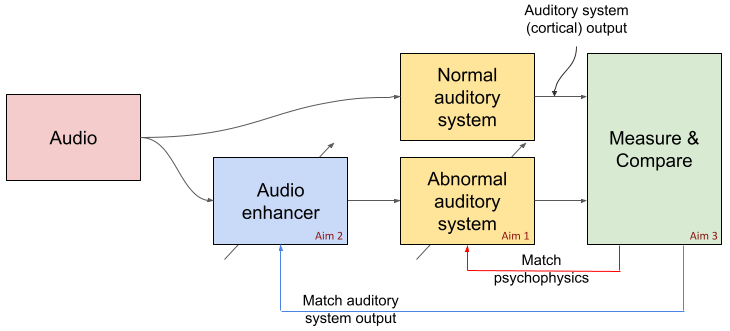}}
  \caption{The system architecture for our hyper-personalized hearing system. We first train the abnormal auditory system block to match the performance of each subject on a range of psychophysics tests. Then this model is frozen, becoming a neural proxy, and we train an audio enhancer to adjust the audio presented to the neural proxy of the subject’s auditory system to match the performance of the normal auditory system.
}
  \label{fig:HyperpersonalizedBlockDiagram}
\end{figure}

Our system architecture is shown in Figure \ref{fig:HyperpersonalizedBlockDiagram}. Along the top we have the normal or ideal situation. There are a number of auditory models we can use at this stage \cite{lyon_carfac_2024,drakopoulos_differentiable_2022,zilany_updated_2014}, with varying degrees of abstraction and biophysical plausibility. The more interesting stream is the lower path. To train the hyper-personalized hearing system we first remove the enhancer and learn a model based on a small set of psychoacoustic and speech tests that best captures the subject's hearing abilities. Training large unconstrained models with billions of parameters requires more training data than can be acquired from a single subject. Instead, we propose a combination of regularization technologies, including biophysically plausible  models and Bayesian modeling, to constrain the ``abnormal'' auditory model to something we can learn from a single subject's data \cite{slaney_bayesian_2024}. The result, a neural proxy, encapsulates everything we know about the subject's hearing and the resulting model predicts the subject's responses to any sound.

Our primary goal is to design the external audio enhancer in Figure \ref{fig:HyperpersonalizedBlockDiagram} that modifies a sound presented to the neural proxy, either to match the performance between normal and abnormal models or simply maximize performance along the abnormal path.\footnote{We have noted in pilot experiments that it is often easier for the optimizer to maximize performance than to match an arbitrary (good) result.} The audio enhancer can be arbitrarily complicated, using as many parameters as necessary, because it is trained offline with the neural proxy emulating the subject's response.
An important aspect of this design approach is that all components are differentiable. This is assumed in a conventional DNN where the forward and backward derivatives of a DNN layer, often a matrix multiply and one or more nonlinearities, are easy to compute.

\begin{figure}[!tbp]
  \centering
  \centerline{\includegraphics[width=.9\columnwidth]{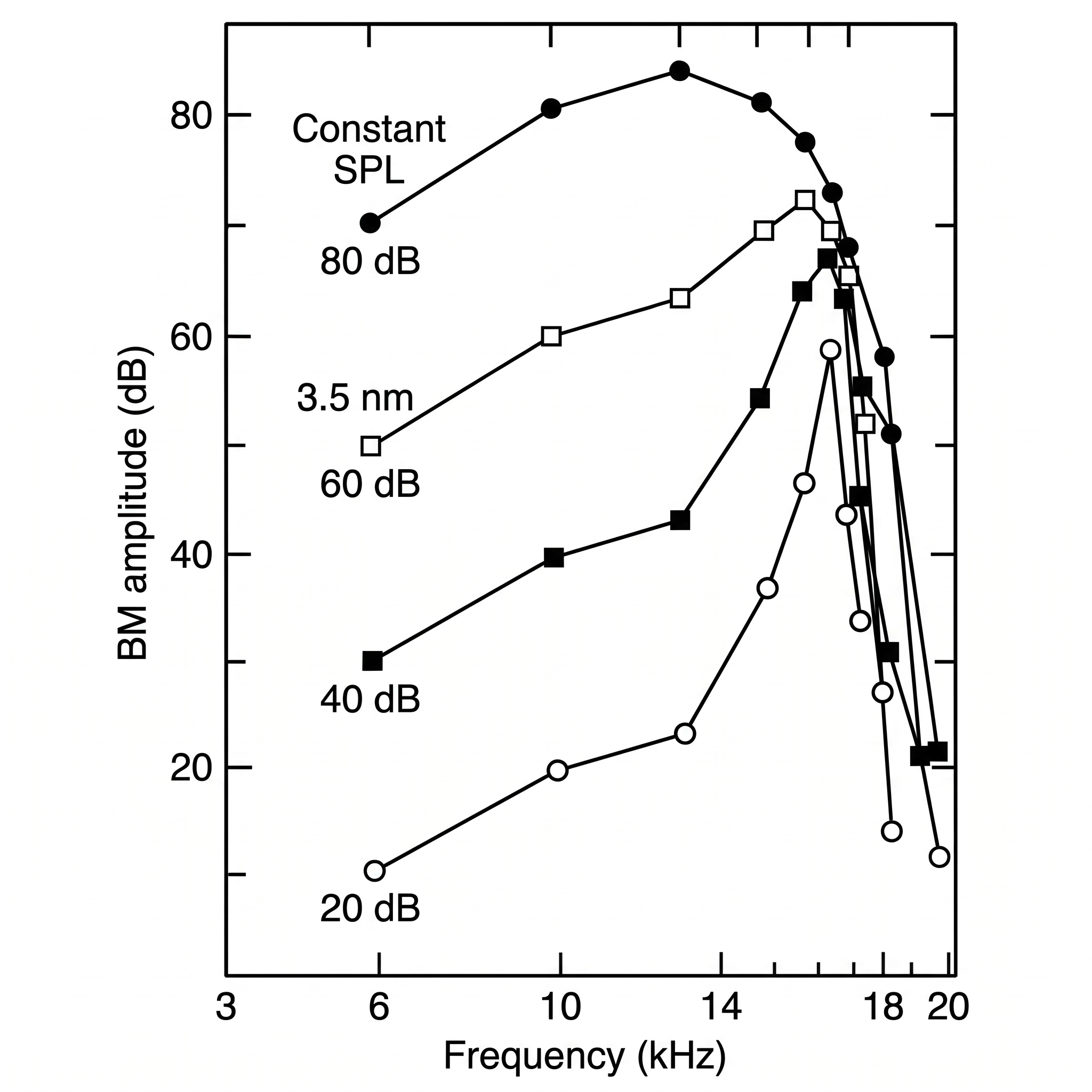}}
  \caption{This plot illustrates the nonlinearities in the cochlea by showing the amount of motion, as the input sound level changes, at various points along the basilar membrane of a guinea pig. 
  As the input level changes over a 60 dB range, the maximum response goes up by only 20 dB, the frequency of the maximum response moves by $1/2$ octave, and
  the bandwidth of the response increases by a factor of 8.  Adapted from \cite{pickles_introduction_2013}.
}
  \label{fig:PicklesBasilarMotion}
\end{figure}

We are interested in biophysically plausible models of the auditory system for two reasons. Most importantly, we do not believe that the auditory system is well modeled by conventional DNNs. The scale of these nonlinearities---our acoustic environment, as shown in Figure \ref{fig:PicklesBasilarMotion}, spans more than 80 dB of sound variation ---far dwarfs what is addressed by commonly used DNN nonlinearities. Matching these nonlinearities is important for the perceptual steps that follow. Secondarily, biophysics constrains the design space, a necessary form of regularization. This is important because we will never get enough data from a subject to train a billion parameter model.\footnote{Perhaps someday we will have enough data that we can address this issue with low rank modifications of a pretrained network\cite{hu_lora_2021}.}

\section{Experiments}
\label{sec:experiments}

In this paper, we describe three pilot experiments to show that these models and the enhancer are trainable. They are as follows: 
\begin{enumerate}
\item Demonstrate we can drive a subject's auditory model towards an auditory goal,
\item Demonstrate we can learn a speech enhancer that compensates for the spectral broadening that is often seen in patients,
\item Demonstrate that we can learn an enhancer that maximizes SPiN performance using a simple speech-recognition model.
\end{enumerate}

\subsection{Training Second Order Sections}
\label{sec:sos}
\begin{figure}[!tbp]
  \centering
  \centerline{\includegraphics[width=0.7\columnwidth]{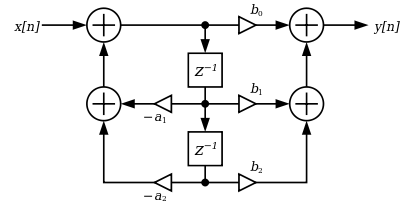}}
  \caption{A signal flow graph that implements a second-order recursive filter, giving a transfer function with complex poles. The blocks labeled $z^{-1}$ represent a single sample delay.
}
  \label{fig:SecondOrderBlockDiagram}
\end{figure}

Conventional DNN structures, such as convolutional networks, are easy to differentiate and push toward a desired solution. But audio signals in systems with long impulse responses are better addressed with infinite impulse response (IIR) filters.
They are often a core feature of biophysical models such as CARFAC\cite{lyon_carfac_2024}. IIR filters have special structures, as shown in the signal flow diagram of the direct form II filter \cite{oppenheim_digital_1975} in Figure \ref{fig:SecondOrderBlockDiagram}. The sound energy enters on the left and continuously cycles through the network, much like an RNN. But now, the behavior of the network is described by roots of a transfer function in the complex plane. The location of these roots determines the stability of the filter and, more importantly, the frequency response. An important question is whether a conventional learning algorithm, i.e. backpropagation, can drive the frequency response through the roots of the system and make the necessary changes in the $a$ and $b$ parameters of the filter.
Several recent papers and our own experience suggest that learning digital filters can be difficult; the filter's parameters are sticky and do not change much from their initializations \cite{anderson_learnable_2023, meng_what_2023, milling_frequency_2026}.

\begin{figure*}[!tbp]
  \centering
  \begin{subfigure}[b]{0.44\textwidth}
        \centering \includegraphics[width=\textwidth]{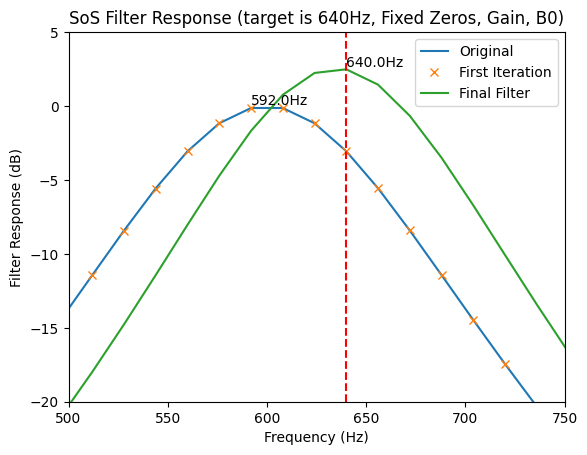}
  \end{subfigure}
  \hfill
  \begin{subfigure}[b]{0.44\textwidth}
    \centering \includegraphics[width=\textwidth]{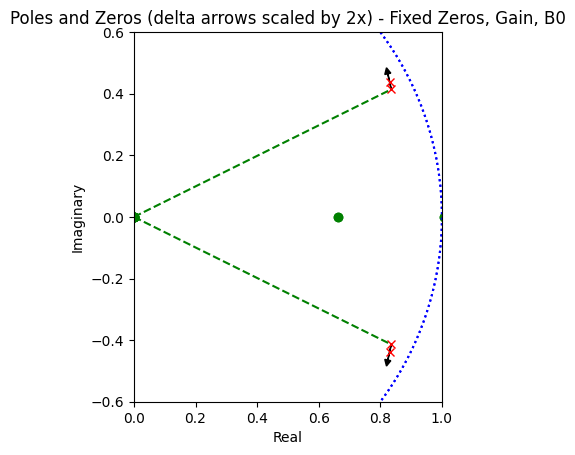}
  \end{subfigure}
  \caption{A second order section implementing a bandpass filter is trainable. Left: The change in frequency response for a filter trained to optimize the SNR at 640 Hz. The filter starts with coefficients that put its center frequency at 592 Hz, and over a number of iterations moves to a CF of 640 Hz. Right: The corresponding poles (x) and zeros (o) plot for the transfer function, indicating the poles have moved to a higher angle, and thus a higher CF.
}
  \label{fig:FilterChange}
\end{figure*}

Figure \ref{fig:FilterChange} shows the result of training the coefficients of our second-order bandpass filter to optimize the perceived SNR for a single frequency at the output of the filter. This emulates a psychoacoustic test that finds the filter channel that optimizes SNR and thus the detection threshold. We implemented the filter and the training in JAX\cite{bradbury_jax_2018}. We estimate the SNR of the filter by taking the FFT of the channel output, calculating the energy at the desired frequency, and dividing by the energy of all the other frequency bins (the noise). The filter will give the best SNR when its center frequency (CF), the peak of the frequency response, is precisely aligned with the desired frequency. Our loss function is the negative of the SNR. The left side of Figure \ref{fig:FilterChange} shows that the filter’s frequency response has moved from its starting position at 592 Hz to the frequency that maximizes the SNR at 640 Hz. The poles of the transfer function have moved to a corresponding higher angle to reflect the desired optimal frequency response, as shown in the right side of Figure \ref{fig:FilterChange}.

\subsection{Spectral Broadening}
\label{sec:broadening}

\begin{figure}[!tbp]
  \centering
  \centerline{\includegraphics[width=\columnwidth]{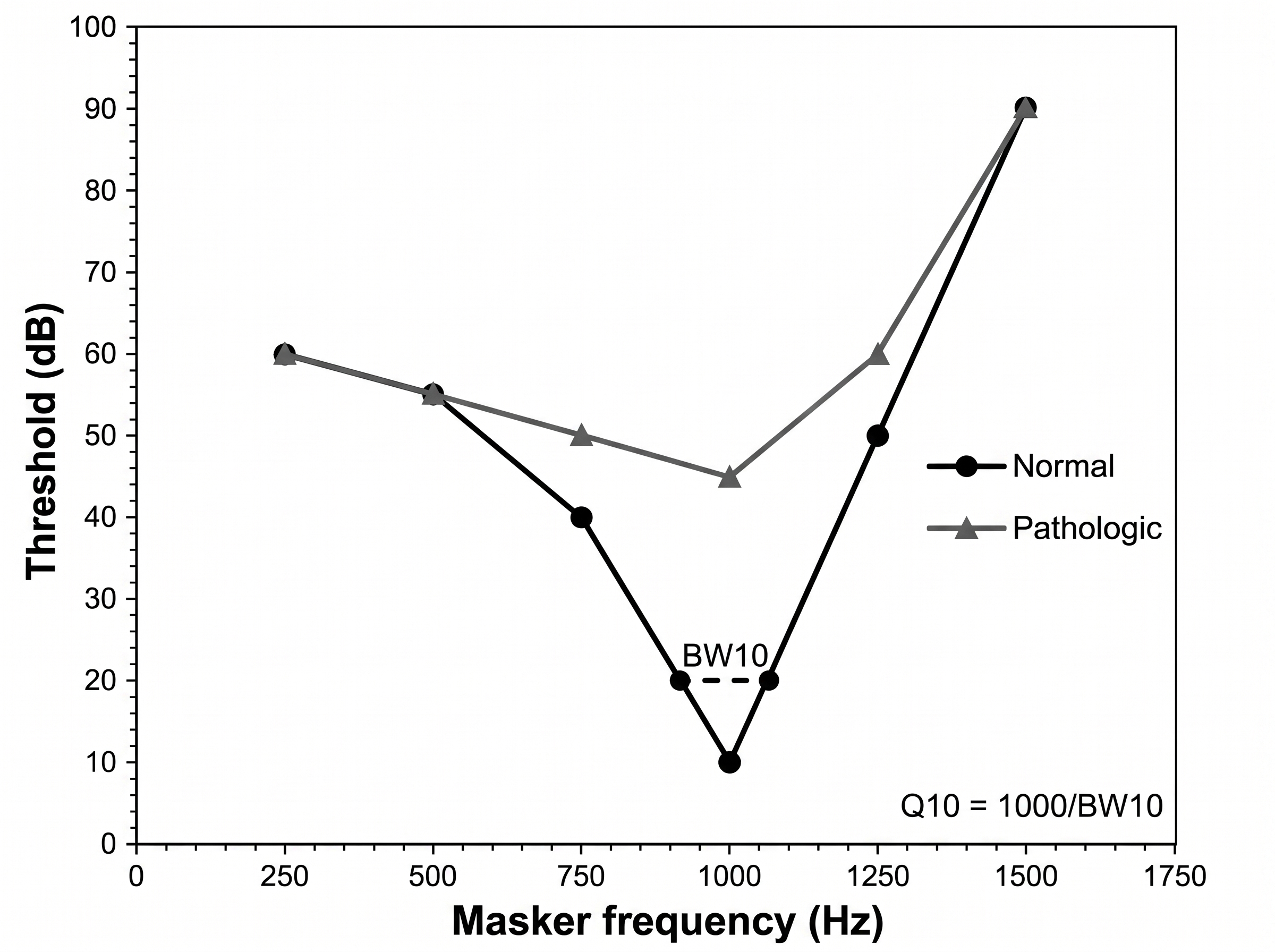}}
  \caption{Auditory channels in impaired auditory systems often exhibit bandwidth widening. Adapted from \cite{cucis_cochlear_2018}.}
  \label{fig:BandwidthWidening}
\end{figure}

A common problem with hearing impairment is a broadening of the cochlear filters, as shown in Figure \ref{fig:BandwidthWidening}. This reduction in spectral sharpening undoubtedly contributes to poorer speech recognition, especially in noise. 
The formant peaks can be enhanced by estimating the spectral envelope and enhancing its contrast \cite{zorila_speech--noise_2012}.
Here we ask if a speech enhancer can perform this calculation without an explicit estimate of the envelope. 
We model a cochlear filter bank using a spectrogram and train a multiplicative network to ``recognize'' spectral peaks and adjust their bandwidth to implement the enhancer in Figure \ref{fig:HyperpersonalizedBlockDiagram}. 

\begin{figure}[!tbp]
  \centering
  \centerline{\includegraphics[width=\columnwidth]{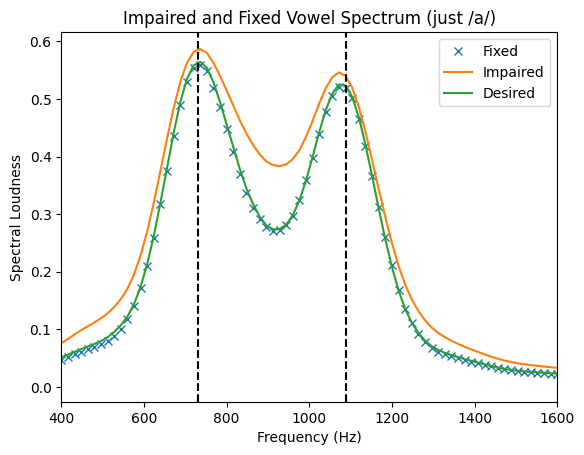}}
  \caption{The average spectral profile of a vowel (/a/) before (in orange) and after (blue x's) enhancement by a spectral enhancer that compensates for the broader spectral filters common to impaired hearing systems. The network is trained using three vowels at random pitches, and this plot shows the average, across pitches, for the impaired and enhanced /a/ vowels. The dashed lines indicate the nominal formant frequencies for an /a/.}
  \label{fig:CompensatedVowel}
\end{figure}

The enhancer's job is to sharpen the spectral peak, so after it is broadened by the degraded audio system, the vowel is correctly perceived. 
We designed an enhancer with 9 convolutional layers, followed by max pooling \cite{murphy_probabilistic_2022} to look for peaks.
Because the enhancer sees vowel spectra at random pitches, the formant shapes are obscured by—and only sparsely sampled under—the harmonic comb.
The enhancer is trained to narrow the formant bandwidth of the presented vowels, reducing it by a factor of 2 in this experiment.
The impaired and enhanced spectral results are shown in Figure \ref{fig:CompensatedVowel}.

\subsection{Speech Enhancement}
\label{sec:speech}

\begin{figure}[!tbp]
  \centering
  \centerline{\includegraphics[width=.8\columnwidth]{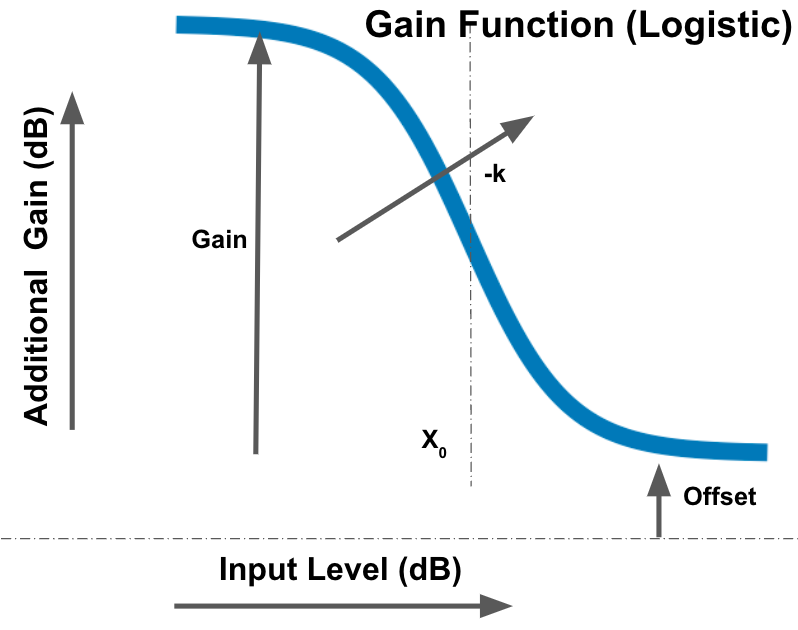}}
  \caption{We learn the 4 parameters of this logistic gain function to implement a simple sound enhancer.}
  \label{fig:logistic}
\end{figure}

In our third experiment we ask if we can learn an enhancer that directly impacts speech recognition. The speech intelligibility index (SII) is a simple model of speech recognition based on a subject's audiogram and the loudness limit of our hearing \cite{pavlovic_speech_1989, google_python_2023}. 
As described by Wiseman \cite{wiseman_speech_2025}: ``The calculation of an individual's SII requires three primary functions: the listener's hearing threshold levels (dB SPL), the stimulus and noise levels (dB SPL), and the weighted importance function based on the type of speech stimuli that will be used, all as a function of frequency.''
To form an audio enhancer we build a multi-band compressor, akin to a conventional hearing aid, to learn the parameters of the gain function shown in Figure \ref{fig:logistic}. The compressor's job is to add gain to the audio at low sound levels, but not overwhelm the auditory system at high levels. We wanted to learn the gain function that would maximize speech intelligibility, as measured by the SII, across all noise levels. 

This particular result was generated with a simple, flat 40 dB hearing loss (HL) across all frequencies.
The enhancement system was built with 18 $1/3$ octave filters, and we used 4 parameters per channel, for a total parameter count of 72.
We then optimized the gain function using a \textit{uniform} distribution of speech and noise levels. This assumption is arbitrary and
serves to demonstrate that we can perform this optimization for any speech and noise distributions.

\begin{figure}[!tbp]
  \centering
  \centerline{\includegraphics[width=\columnwidth]{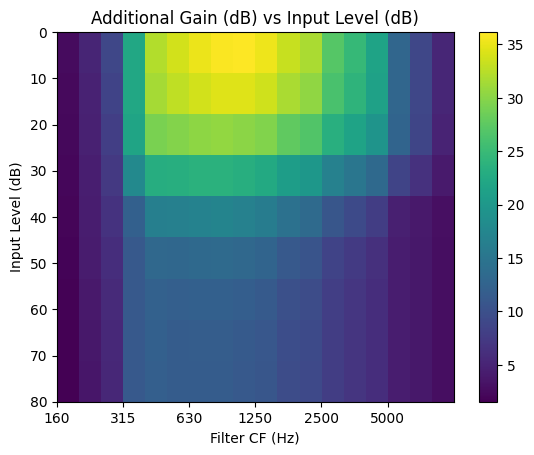}}
  \caption{This is the additional gain, as a function of frequency and input sound level, that is needed to personalize the hearing enhancer for a range of input SNRs. 
  The maximum additional gain is applied in the center frequencies and adds up to 35 dB of additional gain to the input.}
  \label{fig:EnhancedSpeechGain}
\end{figure}

The resulting gain learned under these conditions is shown in Figure \ref{fig:EnhancedSpeechGain}. There is little additional gain at low and high frequencies, as they 
do not contribute much to the SII. The primary gain is provided between 400 and 2500 Hz, and in this case is about 35 dB at low levels that would otherwise be inaudible, declining to zero additional gain above 30 dB input sound level.

The important message in this demonstration is that the enhancer is completely trained from the individual's audiogram, an estimate of the speech and noise levels that are present in the environment, and a simple model of how the auditory system recognizes speech.

\section{Conclusions}
In this work we propose the creation of a hyper-personalized model of an individual subject's complete auditory system. We argue that biophysically plausible models of the auditory system are important, both to account for the high dynamic range inherent in auditory perception, as well as an important regularization approach to keep the number of parameters small enough to learn from a single subject's threshold and supra-threshold tests. We show that these models, even though they are not built with conventional DNN structures, can still learn from auditory data, and represent a neural proxy for the individual's auditory system.  We freeze this model and build enhancers to compensate for abnormalities in the individual auditory system.  We then demonstrate that two simple enhancers, which process the audio data before it is received by the auditory system, can be trained using the neural proxy to optimize the overall system's performance.  We believe these hyper-personalized audio enhancers are the future of hearing assistance.

\begin{acknowledgments}
We appreciate many useful conversations we have had on these subjects with Richard F. Lyon and Soohyun Kim.
We appreciate support from the Stanford Initiative to Cure Hearing Loss and the Stanford Center for Digital Health.
\end{acknowledgments}


\bibliographystyle{IEEEtran}
\bibliography{refs}

\end{document}